\pdfoutput=1
\documentclass[conference]{IEEEtran}
\IEEEoverridecommandlockouts

\usepackage{cite}
\usepackage{amsmath,amssymb,amsfonts}
\usepackage{graphicx}
\usepackage{textcomp}
\usepackage{xcolor}
\usepackage{booktabs}
\usepackage[hyphens]{url}
\usepackage{hyperref}

\newcommand{\ShkOneSweepThirtyPreTxsDay}{310.39}
\newcommand{\ShkOneSweepThirtyWkOneTxsDay}{1{,}179}

\newcommand{\ShkOneSweepThirtyWkOnePpmlFeeDid}{3.177}
\newcommand{\ShkOneSweepThirtyWkOnePpmlFeeCiLo}{2.096}
\newcommand{\ShkOneSweepThirtyWkOnePpmlFeeCiHi}{4.486}
\newcommand{\ShkOneSweepThirtyWkOnePpmlFeePriceDid}{3.181}

\newcommand{\ShkOneSweepThirtyWkTwelvePpmlFeeDid}{2.302}

\newcommand{\ShkOneSweepThirtyPostTwentyEightPpmlFeeDid}{1.816}

\newcommand{\ShkOneRreuseKeysRecoverable}{157}

\newcommand{\ShkOneRreuseExcludedTxsInrange}{166}

\newcommand{\ShkOneSweepThirtyWkOneRreuseExclPpmlFeeDid}{3.177}

\newcommand{\ShkOneSweepThirtyPeakRelDay}{2}

\newcommand{\ShkOneSweepThirtyPeakXPre}{8.87}

\newcommand{\ShkOneBitcoinWalletVThreeOneFiveTagRelDay}{1}

\newcommand{\ShkTwoMilksadbitforgeWpkhWkOnePpmlFeeDid}{0.926}
\newcommand{\ShkTwoMilksadbitforgeWpkhWkOnePpmlFeeCiLo}{0.848}
\newcommand{\ShkTwoMilksadbitforgeWpkhWkOnePpmlFeeCiHi}{0.964}

\newcommand{\ShkThreeLedgerrecoverUpgradeWkOnePpmlFeeDid}{1.605}

\newcommand{\ShkThreeConnectkitWpkhWkOneDid}{1.231}
\newcommand{\ShkThreeConnectkitWpkhWkOnePpmlFeeDid}{0.77}

\newcommand{\ShkThreeConnectkitFeeRateWkOneOverPre}{3.1}

\newcommand{\ShkFourPTwoWpkhNetThirtyDExcessBtc}{114{,}003.48}

\newcommand{\ShkFourOneOfOnePreTxsDay}{2{,}271.45}
\newcommand{\ShkFourOneOfOneWkOneTxsDay}{13{,}699}

\newcommand{\ShkFourOneOfOnePpmlFeeDid}{4.349}
\newcommand{\ShkFourOneOfOnePpmlFeeCiLo}{2.969}
\newcommand{\ShkFourOneOfOnePpmlFeeCiHi}{7.212}
\newcommand{\ShkFourOneOfOnePpmlFeePriceDid}{4.567}

\newcommand{\ShkFourOneOfOneTxPFifty}{3}
\newcommand{\ShkFourOneOfOneTxPNinety}{22}
\newcommand{\ShkFourOneOfOneBtcPFifty}{3}
\newcommand{\ShkFourOneOfOneBtcPNinety}{20}

\newcommand{\ShkFourWshAllExlnNetThirtyDExcessBtc}{49{,}665.88}

\newcommand{\ShkFourWshTwoOfThreeTxPFifty}{5}

\newcommand{\ShkFourShTwoOfThreeTxPFifty}{10}

\newcommand{\ShkFourWshThreeOfFiveTxPFifty}{6}

\newcommand{\ShkFourWshThreeOfFiveBtcPFifty}{2}

\newcommand{\ShkFourTwoOfTwoCleanPpmlFeeDid}{3.071}

\newcommand{\ShkFourGeSixKeyTxPFifty}{16}

\newcommand{\ShkFourGeSixKeyWkOneTxs}{61}

\newcommand{\ShkFourLnPostThirtyLnSharePct}{82.2}

\newcommand{\ShkFourFpPTwoWpkhVulnPreTwentyNineDNOutOnePct}{36.73}

\newcommand{\ShkFourFpPTwoWpkhVulnWkOneSevenDNOutOnePct}{60.08}

\newcommand{\ShkFourFpPTwoWshExLnPreTwentyNineDNOutOnePct}{16.83}

\newcommand{\ShkFourFpPTwoWshExLnWkOneSevenDNOutOnePct}{66.78}

\newcommand{\ShkFourFpNegPTwoPkhWkOneSevenDNOutOnePct}{60.48}

\newcommand{\ShkFourTierPTwoWpkhVulnOneTxSurge}{4.04}

\newcommand{\ShkFourTierPTwoWshExLnFiveBtcSurge}{112.38}
\newcommand{\ShkFourTailTwoZeroTwoSixZeroNinePTwoWpkhFullVulnDid}{1.2}
\newcommand{\ShkFourTailTwoZeroTwoSixZeroNinePTwoWpkhFullVulnCiLo}{0.877}
\newcommand{\ShkFourTailTwoZeroTwoSixZeroNinePTwoWpkhFullVulnCiHi}{1.584}

\newcommand{\ShkFourSpotMsGeSixCompressedClassMatches}{12}

\newcommand{\EcnSTwentyThreeWpkhMilksadbitforgePermP}{0.5}

\newcommand{\EcnSTwentyThreeUpgradeLedgerrecoverPermP}{0.045}

\newcommand{\EcnSFourMsGeSixColdcardPermP}{0.12}

\newcommand{\EcnConcAndroidSweepThirtyWkOneWkOneToptenSharePct}{1.8}
\newcommand{\EcnConcAndroidSweepThirtyWkOneWkOneDidExtopten}{3.343}

\newcommand{\EcnConcLedgerrecoverUpgradeWkOneToptenSharePct}{48.6}
\newcommand{\EcnConcLedgerrecoverUpgradeWkOneDidExtopten}{1.382}

\newcommand{\EcnConcColdcardWpkhWkOneToptenSharePct}{1}
\newcommand{\EcnConcColdcardWpkhWkOneDidExtopten}{5.044}

\newcommand{\RegRandstormTrPreMean}{123.05}

\newcommand{\RegRandstormPpmlFeeDid}{0.872}
\newcommand{\RegRandstormPpmlFeeCiLo}{0.692}
\newcommand{\RegRandstormPpmlFeeCiHi}{1.193}

\newcommand{\RegRandstormMdeExcessTxsDayEightyPct}{68.9}
\newcommand{\RegRandstormMdePctOfPreMean}{56}

\newcommand{\RegRandstormPlaceboP}{0.35}

\newcommand{\RegRandstormPHolmSeventeen}{1}

\newcommand{\RegTrustWalletDirectPpmlFeeDid}{1.074}
\newcommand{\RegTrustWalletDirectPpmlFeeCiLo}{1.024}
\newcommand{\RegTrustWalletDirectPpmlFeeCiHi}{1.168}

\newcommand{\RegTrustWalletDirectMdeExcessTxsDayEightyPct}{1{,}531.8}
\newcommand{\RegTrustWalletDirectMdePctOfPreMean}{18.1}

\newcommand{\RegTrustWalletDirectPlaceboP}{0.82}

\newcommand{\RegTrustWalletDirectPHolmSeventeen}{0.37}

\newcommand{\RegHolmFamilySize}{17}

\newcommand{\RegHolmSignificantNew}{1}

\newcommand{\RegHolmSeventeenLedgerRecoverUpgradeP}{0.014}

\newcommand{\RegRandstormFirstHeight}{816{,}657}
\newcommand{\PinTip}{978{,}255}
\newcommand{\PinDate}{30~November 2026}

\newcommand{\RreuseSigs}{66{,}271{,}095}
\newcommand{\RreuseScanHi}{278{,}195}
\newcommand{\RreuseGroups}{164}
\newcommand{\RreuseGroupSigs}{457}

\newcommand{\RreuseKeysClosure}{157}

\newcommand{\RreuseUnattributedSigs}{6}

\newcommand{\MilksadScripts}{314{,}771}
\newcommand{\MilksadRemovedWpkh}{603}
\newcommand{\MilksadRemovedSh}{869}
\newcommand{\MilksadRemovedPkh}{92}

\newcommand{\CoxShkFourWpkhHr}{17.42}

\newcommand{\CoxShkFourWshHr}{23.00}

\newcommand{\CoxRevTwoOfThreeHr}{11.0}

\newcommand{\CoxRevThreeOfFiveHr}{9.4}

\newcommand{\CoxRevGeSixHr}{28.3}

\newcommand{\KmShkOneExcessPctDayThirty}{0.49}
\newcommand{\KmShkFourWpkhEntryOutputs}{32{,}488{,}752}
\newcommand{\KmShkFourWpkhWkOneRatio}{7.526}
\newcommand{\KmShkFourWpkhExcessPctDayThirty}{1.57}

\newcommand{\KmShkFourWshWkOneRatio}{9.724}
\newcommand{\KmShkFourWshExcessPctDayThirty}{1.92}
\newcommand{\KmTwentyThreeMin}{$-$2.54}
\newcommand{\KmTwentyThreeMax}{0.52}

\newcommand{\PlaceboNShkOne}{268}
\newcommand{\PlaceboNTwentyThree}{112}
\newcommand{\PlaceboNShkFour}{156}
\newcommand{\PlaceboFloorShkOne}{0.0037}
\newcommand{\PlaceboFloorShkFour}{0.0064}

\newcommand{\CwVictims}{4{,}925}
\newcommand{\CwBtc}{1{,}405.07}
\newcommand{\BdlPrimaryBtc}{1{,}383.75}
\newcommand{\BdlExtendedBtc}{1{,}429.76}

\newcommand{\GalaxyGapLo}{289.24}
\newcommand{\GalaxyGapHi}{386.24}
\newcommand{\SweepTxs}{4{,}017}

\newcommand{\SweepShareByDayZeroPct}{75.9}
\newcommand{\SweepShareByDayOnePct}{96.8}

\newcommand{\HolderShareByDayOnePct}{28.7}
\newcommand{\PrebugExcessBtc}{9{,}174.86}
\newcommand{\PrebugPFifty}{2}

\newcommand{\AuditDrainedMultisigUtxos}{0}

\newcommand{\AuditDrainedSingleKeyPctBtc}{100}
\newcommand{\AuditPrebugTxDidWkOne}{8.629}
\newcommand{\AuditPrebugTxDidWkOneP}{0.0013}
\newcommand{\AuditPrebugTxsDayZero}{115}
\newcommand{\AuditPrebugTxsDayOne}{1{,}834}
\newcommand{\AuditHoldersDayZeroShareExcessBtcPct}{0.7}
\newcommand{\AuditGalaxyGapLoPctOfExcess}{0.25}
\newcommand{\AuditGalaxyGapHiPctOfExcess}{0.34}
\newcommand{\AuditPTwoPkhControlTxWkOneOverPre}{1.191}
\newcommand{\AuditPTwoPkhControlFixedCohortWkOneHr}{0.426}
\newcommand{\AuditRreuseWkOneRemovedAllAgesTxs}{59}
\newcommand{\AuditRreuseWkOneRemovedGeThirtyDTxs}{0}
\newcommand{\AuditPrebugTopOneTxShareBtcExcessPct}{3.6}
\newcommand{\AuditPrebugTopTenTxShareBtcExcessPct}{17.2}
\newcommand{\ConcShkFourWpkhTopOneTxShareBtcExcessPctPostThirty}{2.1}
\newcommand{\ConcShkFourWpkhTopTenTxShareBtcExcessPctPostThirty}{14.4}
\newcommand{\ConcShkFourWshAllTopOneTxShareBtcExcessPctPostThirty}{39.3}

\newcommand{\ConcShkFourWshAllExlnTopOneTxShareBtcExcessPctPostThirty}{39.5}

\newcommand{\ConcShkFourWshThreeOfFiveTopOneTxShareBtcExcessPctPostThirty}{90.4}

\newcommand{\ConcShkFourWpkhDistinctDestWkOne}{88{,}488}

\newcommand{\ConcShkOneSweepThirtyExcessTxWkOne}{6{,}080.2}
\newcommand{\TransShkFourPTwoWpkhVulnToPTwoWshPctPre}{2.67}

\newcommand{\TransShkFourPTwoWpkhVulnToPTwoWshPctWkOne}{5.74}

\newcommand{\TransShkFourWshTwoOfThreeToPTwoWpkhPctPre}{17.9}

\newcommand{\TransShkFourWshTwoOfThreeToPTwoWpkhPctWkOne}{39.67}

\newcommand{\TransShkFourWshThreeOfFiveToPTwoWpkhPctPre}{19.15}

\newcommand{\TransShkFourWshThreeOfFiveToPTwoWpkhPctWkOne}{49.09}

\newcommand{\TransShkFourWshTwoOfThreeVwToPTwoWpkhPctPre}{10.74}
\newcommand{\TransShkFourWshTwoOfThreeVwToPTwoWpkhExTopOnePctPre}{14.01}

\newcommand{\TransShkFourWshTwoOfThreeVwToPTwoWpkhPctWkOne}{51.72}
\newcommand{\TransShkFourWshTwoOfThreeVwToPTwoWpkhExTopOnePctWkOne}{34.03}
\newcommand{\TransShkFourWshTwoOfThreeTopOneTxShareOutputValuePctWkOne}{28.24}

\newcommand{\PaperTitle}{When Do Bitcoin Holders Rotate Their Keys?}
\newcommand{\PaperSubtitle}{Evidence from Wallet Vulnerability Disclosures, 2013--2026}

\hypersetup{pdftitle={\PaperTitle{} \PaperSubtitle}, pdfauthor={Saurabh Kumar, Marisha Sahay}}

\begin{document}

\title{\PaperTitle\\
{\LARGE \PaperSubtitle}}

\author{
\IEEEauthorblockN{Saurabh Kumar, Marisha Sahay}
\IEEEauthorblockA{Bitcoin Data Labs\\
\{sorukumar, marishasahay\}@bitcoindatalabs.org}
}

\maketitle
\thispagestyle{plain}
\pagestyle{plain}

\begin{abstract}
Bitcoin holders keep long-term savings in cold storage: offline keys rarely spent. When a wallet key-generation flaw
is disclosed, patching software does not protect existing weak keys; holders must move coins on chain, and
multisignature vaults require several signers. Prior studies count weak keys and stolen coins, not the holders who
rotated theirs. Because Bitcoin transactions do not label wallets, we compare dormant spends matching each exposed
script type and creation window against matched unexposed controls through block \PinTip{} (\PinDate). Placebo dates
check each estimate. Holders moved quickly when coins were being stolen, and not detectably otherwise. After the 2013
Android random-number alert, single-output sweeps of vulnerable-era keys rose \ShkOneSweepThirtyWkOnePpmlFeeDid-fold in
Week~1 relative to matched payments. After the 2026 Coldcard drain, spends of vulnerable-era single-key outputs rose
\ShkFourOneOfOnePpmlFeeDid-fold; their 30-day excess was \ShkFourPTwoWpkhNetThirtyDExcessBtc{}~BTC, half moved by
day~\ShkFourOneOfOneBtcPFifty{} while attackers took most stolen coins on day~0. Counting transactions, 2-of-3 and
3-of-5 native-SegWit (\texttt{P2WSH}) vaults moved later, by day~\ShkFourWshTwoOfThreeTxPFifty{}
to~\ShkFourWshThreeOfFiveTxPFifty, and larger vaults later still; no multisignature output was drained. Randstorm---a
broad 2023 flaw without known theft---moved no dormant outputs above our \RegRandstormMdePctOfPreMean\% detection
floor, nor did narrow or patched 2023 disclosures. Only a small, concentrated bump in \texttt{P2WSH} upgrades after
Ledger Recover survives multiple-testing correction. Multisignature buys days of safety, but under active theft day-0
losses dominate; incident timelines and wallet tools must close that multi-day gap.

\end{abstract}

\begin{IEEEkeywords}
Bitcoin, cold storage, key rotation, key compromise, random number generation, multisignature, coordinated
vulnerability disclosure, difference-in-differences, measurement
\end{IEEEkeywords}

\section{Introduction}
\label{sec:intro}

Bitcoin is a payment system in which coins are controlled by private keys. Whoever holds a key can spend the coins
it protects, so a key that someone else can compute puts those coins at risk. Holders who keep savings for years
usually keep the keys offline, in hardware devices or in multisignature vaults whose keys are split among several
people; this practice is called cold storage. Its security rests on the keys having been generated with enough
randomness.

That assumption has failed more than once. In August 2013 a flaw in Android's random-number generator let anyone
compute private keys from signatures made by Android wallets, and coins were stolen before an alert told users to
move them~\cite{bitcoinorg2013android,cve20137372,bos2014ecc}. In 2023 several key-generation flaws were disclosed in
wallet software and in multi-party signing protocols~\cite{milksad2023,cve202339910,donjon2023trustwallet,fireblocks2023bitforge},
among them Randstorm, a weakness in browser wallets created from 2011 to 2015 that no fix can reach for keys already
made~\cite{unciphered2023randstorm}.
In July 2026 attackers swept \CwVictims{} addresses created by Coldcard hardware wallets whose firmware had used a
weak random-number generator since 2021; the vendor published an advisory the same day and an emergency firmware
hotfix the next day~\cite{coldcardwatch2026,galaxy2026coldcard,coinkite2026advisory}.

A software update fixes the flaw for keys made afterwards, but not for keys already in use. Coins on a weak key stay
at risk until their holder moves them to a new key, which costs a fee, needs the offline device and, for a
multisignature vault, the cooperation of several key holders. This differs from patching. Earlier papers in this
series measured how Lightning node operators patch their software, and found that most follow the release
schedules of the platforms they run on~\cite{kumar2026upgradedynamics,kumar2026clientdiversity}. Rotating keys is the
step that patching cannot replace, and its speed sets how long the coins stay exposed.

This paper measures that speed on the public ledger. We ask how fast holders moved coins after key-compromise
disclosures from 2013 to 2026; whether vaults that need more signers moved later; whether active theft moved holders
more than disclosures without an exploit; how much unaffected cold storage moved as a precaution, and into what
kind of output; and how holders' speed compares with the attackers'. Because the ledger does not label wallets, we identify rotation by timing and comparison: spends of dormant outputs
matching the exposed script type and creation window against matched unexposed controls, verified with placebo dates,
power bounds on every null, and multiple-testing correction (Section~\ref{sec:methods} logs the post-probe
specification and two late-added tests).

We found no prior measurement of how Bitcoin holders rotate keys after such disclosures.

We find that holders moved when coins were being stolen, and not detectably otherwise:
\begin{itemize}
\item After the 2013 Android alert, single-output sweeps of keys created during the vulnerable years rose
  \ShkOneSweepThirtyWkOnePpmlFeeDid-fold in the first week relative to matched two-output spends, peaking on
  day~\ShkOneSweepThirtyPeakRelDay. None of the \PlaceboNShkOne{} quiet dates of 2013 gives an estimate as extreme
  (Section~\ref{sec:res:android}).
\item After the 2026 Coldcard drain, \ShkFourPTwoWpkhNetThirtyDExcessBtc{}~BTC of exposed single-key outputs moved in
  excess of the baseline within 30 days, half of it by day~\ShkFourOneOfOneBtcPFifty. The attackers were faster:
  they took \SweepShareByDayZeroPct\% of what they swept by the end of day~0 (Section~\ref{sec:res:coldcard}).
\item Vaults that need more signers moved later, and none of them lost coins: every drained output was single-key.
  Counting transactions, 2-of-3 and 3-of-5 vaults reached half of their excess by day~\ShkFourWshTwoOfThreeTxPFifty{}
  and day~\ShkFourWshThreeOfFiveTxPFifty, and the few vaults of six or more keys later still
  (Section~\ref{sec:res:quorum}).
\item Some movement looks precautionary. Single-key outputs created before the flawed firmware shipped also moved,
  \PrebugExcessBtc{}~BTC in excess within 30 days, spread over many transactions. The share of exposed single-key
  spends whose largest output was a \texttt{P2WSH} (script-hash, mostly multisignature) output rose from
  \TransShkFourPTwoWpkhVulnToPTwoWshPctPre\% to \TransShkFourPTwoWpkhVulnToPTwoWshPctWkOne\% in Week~1
  (Section~\ref{sec:res:who}).
\item Randstorm, a broad flaw with no known theft, moved no dormant outputs that we could detect, though only a rise
  of more than \RegRandstormMdePctOfPreMean\% of the baseline could have been seen. The 2023 disclosures that were
  narrow, already fixed or a matter of trust moved nothing that survives correction for multiple tests, except
  single-key to \texttt{P2WSH} upgrades after Ledger Recover, about half of them carried by ten receiving scripts
  (Section~\ref{sec:res:twentythree}).
\end{itemize}

The same gap between fixing software and replacing keys was measured on the web after the Heartbleed disclosure,
where most affected certificates had not been replaced weeks after most servers were patched~\cite{durumeric2014heartbleed,zhang2014reissue};
where keys protect money directly, the holder's own schedule is likely to set the exposure window there too.
Section~\ref{sec:background} describes the events and related work, Section~\ref{sec:data} the data,
Section~\ref{sec:methods} the method, Section~\ref{sec:results} the results and Section~\ref{sec:discussion} what
they mean and where they stop.

\section{Background and related work}
\label{sec:background}

\subsection{Outputs, keys and rotation}
A Bitcoin output is locked by a script. The common single-key forms are pay-to-public-key-hash (\texttt{P2PKH}) and
its segregated-witness version (\texttt{P2WPKH}); a vault that needs $m$ of $n$ keys is usually a multisignature (\texttt{OP\_CHECKMULTISIG})
script inside pay-to-script-hash (\texttt{P2SH}) or native segregated-witness script-hash (\texttt{P2WSH}). The ledger shows
the script type of every output and the block that created it. It shows the keys and, for a vault, the full
$m$-of-$n$ script only when the output is spent. Nothing on the ledger names the wallet or the device.

Rotating a key means spending the outputs it protects into outputs of a new key. A holder who rotates in response
to a flaw typically sweeps all of a wallet's outputs to one fresh output, so a rotation wave shows up as a burst of
spends of old outputs, many of them with a single output and no change. In a multisignature vault, the signers must
first generate and verify new keys and then sign together; each extra signer adds a person to that ceremony.

\subsection{The events}
Table~\ref{tab:events} lists the events. Two were active thefts announced to users within a day or two. The August
2013 Android alert followed thefts that exploited repeated signature nonces; Android wallets were told to rotate,
and the Bitcoin Wallet app shipped an update that swept old keys to new ones
automatically~\cite{bitcoinorg2013android,cve20137372,schildbach2013wallet}. Its version~3.15 was tagged on
day~\ShkOneBitcoinWalletVThreeOneFiveTagRelDay. The 2026 Coldcard drain began on 30~July 2026; Coinkite published an advisory the same day, followed by an emergency
firmware hotfix on 31~July, telling holders that updating firmware would not protect existing seeds and that funds
had to be moved~\cite{coinkite2026advisory}. Coldcard Watch compiled the victim addresses and Galaxy Research the loss
totals~\cite{coldcardwatch2026,galaxy2026coldcard}.

The 2023 events differ in kind. The Trust Wallet browser extension generated weak seeds for about ten days in late
2022, and the flaw was disclosed in April 2023~\cite{donjon2023trustwallet,cve202331290,trustwallet2023postmortem}. A
seed derives Bitcoin keys as well as keys for other chains, but the extension showed no Bitcoin addresses until May
2023~\cite{trustwallet2023btcextension}, so a weak seed holds Bitcoin only if its owner imported it into another wallet. Milk Sad, the
weak seed generator of Libbitcoin Explorer, was disclosed on 8~August 2023, a month after a theft wave that drained
its weak wallets~\cite{milksad2023,cve202339910}. BitForge, disclosed a day later, affected threshold-signature
servers that were patched before disclosure, with no exploit known~\cite{fireblocks2023bitforge}. Ledger Recover, a
seed-backup service announced in May 2023, changed what users believed about their devices but compromised no
key~\cite{ledger2023recover}. The Ledger Connect Kit compromise of December 2023 drained Ethereum-based applications
and touched no Bitcoin signing, so we use it as a placebo~\cite{ledger2023connectkit}. Randstorm, disclosed on
14~November 2023, is the broadest of the 2023 flaws: browser wallets built on an early JavaScript library drew weak
randomness from 2011 to 2015, no theft was reported, and keys already made cannot be fixed~\cite{unciphered2023randstorm}.

\emph{Which events.} An event is in the study if it has a public disclosure day that a primary source dates; if it let
others compute Bitcoin private keys through key, seed or nonce generation; if its affected outputs can be defined on
the ledger by script type and creation period before outcomes are seen; and if those outputs have enough dormant
volume to test a first-week response. Android 2013, Trust Wallet, Milk Sad, Randstorm and Coldcard meet the rule.
Ledger Recover, BitForge and Connect Kit fail it and are kept as contrasts: a trust shock with no flaw, a
threshold-signing flaw with no script-type footprint, and a compromise of Ethereum-based applications. Scans for
repeated nonces~\cite{bos2014ecc} documented thefts after the fact rather than marking a disclosure day for a defined
set of outputs, and Dark Skippy describes an attack by malicious signer firmware, not a flawed product~\cite{darkskippy2024}.
Two events may meet the rule but are not measured here: the Cake Wallet seed flaw of 2020--2021, which has two
candidate disclosure days~\cite{milksad2024cakewallet}, and Ill Bloom, a set of wallets with weak randomness reported
in 2026 whose Bitcoin wallets are not yet confirmed~\cite{coinspect2026illbloom}.

\subsection{Related work}
Measurement of weak keys on Bitcoin has focused on the attacker's side. Bos et al.\ scanned the ledger for repeated
signature nonces, including those of the 2013 Android flaw~\cite{bos2014ecc}, Breitner and Heninger recovered keys
from biased nonces with lattice methods~\cite{breitner2019biased}, and Jacquot and Donnet extended cross-chain
nonce-reuse recovery and attacker-sweep honeypots~\cite{jacquot2026oops}. Recent work also proposes zero-knowledge
recovery protocols motivated by the 2026 Coldcard flaw~\cite{kiraz2026zscape} and surveys cryptographic key-recovery
designs~\cite{becerrasanchez2026sok}, without measuring post-disclosure defender rotation on chain. The Milk Sad researchers enumerated weak
seeds and the wallets they produced~\cite{milksad2023}; Coldcard Watch and Galaxy Research counted the 2026 victims
and losses~\cite{coldcardwatch2026,galaxy2026coldcard}. We use these lists only to remove attacker transactions from
the counts of holders' moves. Studies of the unspent-output set describe the shares of script types and
multisignature forms at a point in time~\cite{delgado2018utxo,perezsola2019dust}, and Lightning channel closes can
be recognised from their scripts and timing~\cite{kappos2021lightning,kumar2026forceclosecosts}; we use the latter to
remove channel closes from 2-of-2 counts. On the web, studies of the Heartbleed disclosure found that certificate
reissue and revocation lagged far behind patching~\cite{durumeric2014heartbleed,zhang2014reissue}. Earlier papers in
this series measured how Lightning operators patch their nodes~\cite{kumar2026upgradedynamics,kumar2026clientdiversity}
and how Bitcoin nodes and mining pools adopt default mempool policy changes~\cite{kumar2026mempoolpolicy}.

\section{Data}
\label{sec:data}

\subsection{The ledger}
We use a linked copy of the Bitcoin ledger in which every input points to the output it spends, with that output's
script type, value and creation block. Every query is capped at block \PinTip, the last block of \PinDate. For each
spend we know the age of the spent output in blocks, the number of outputs of the spending transaction, the script
type of its largest output, and, for multisignature inputs, the redeem or witness script. We decode $m$-of-$n$ from
that script; scripts longer than 200 bytes---which arise for vaults of six or more keys---are stored by byte length only;
spot-checking 12 full scripts from a node in each of the three observed length classes matched the assigned quorum in
\ShkFourSpotMsGeSixCompressedClassMatches{} of 12 cases. Fee rates come from the ledger; daily prices from Coin
Metrics~\cite{coinmetrics}.

An output is dormant when it is at least 30, 180 or 365 days old in blocks when spent. Each treated series is a
daily count of distinct transactions spending at least one dormant output of the exposed kind, with the BTC they
spend. For 2013 the treated outputs are \texttt{P2PKH} outputs created between block 100{,}000 and the day before the
alert (``Android-era''); for 2023 they are dormant \texttt{P2WPKH} and \texttt{P2WSH} outputs and the
\texttt{P2WPKH}$\to$\texttt{P2WSH} upgrades; for 2026 they are \texttt{P2WPKH} outputs created from block 674{,}700 (March 2021, when Coldcard v4.0.1 shipped)
through block 907{,}000 for the 30-day $\geq$365-day dormant cohort---and through block 960{,}182 for the post-30-day
tail---(``vulnerable-era''), plus all dormant \texttt{P2WSH} vaults regardless of creation block (because multisignature
vaults rotate cosigners across firmware eras and per-quorum counts are small), split by decoded quorum. Taproot
(\texttt{P2TR}) outputs are excluded because key-path spends conceal whether a multisignature policy sits behind them. The two
registered tests use \texttt{P2PKH} outputs created from 2011 to 2015 (Randstorm) and \texttt{P2WPKH} outputs created
from the first day of the Trust Wallet weak-key window to the day before its disclosure.

\subsection{Separating owners from attackers and Lightning}
Attackers' sweeps would inflate holders' counts, so every event has an exclusion.
\begin{itemize}
\item \emph{Coldcard 2026.} We drop the \SweepTxs{} sweep transactions that spent outputs of the \CwVictims{} victim
  addresses compiled by Coldcard Watch~\cite{coldcardwatch2026}; below we compare its totals with our own sums on
  the ledger.
\item \emph{Milk Sad 2023.} The project publishes weak-wallet address lists, not theft
  transactions~\cite{milksad2023}. A second version of every 2023 result drops each transaction that spends an
  output paying one of the \MilksadScripts{} listed scripts, at any age. This drops the owners' own sweeps of weak
  wallets as well as thefts, so it also removes some of the movement we measure. Over the 2023 panels it removes
  \MilksadRemovedWpkh{} dormant \texttt{P2WPKH}, \MilksadRemovedSh{} \texttt{P2SH} and \MilksadRemovedPkh{}
  \texttt{P2PKH} transactions, and no \texttt{P2WSH} ones.
\item \emph{Android 2013.} We scanned all \RreuseSigs{} ECDSA signatures up to block \RreuseScanHi{} for repeated
  nonces. \RreuseGroups{} repeated values in \RreuseGroupSigs{} signatures make \RreuseKeysClosure{} keys
  recoverable, counting keys whose nonce becomes known through another recoverable key. A version of every 2013
  result drops each transaction that spends a recoverable key after the block it became recoverable, owner and thief
  alike. Around the alert this removes \ShkOneRreuseExcludedTxsInrange{} transactions, none of them in Week~1 of the
  treated or matched-control series. No private key is computed.
\end{itemize}
Lightning channel closes are 2-of-2 spends. We remove a 2-of-2 spend when its outpoint is a public channel's funding
output or when it carries the commitment-transaction markers of BOLT~3~\cite{kappos2021lightning}. Private channels'
cooperative closes carry neither, so cleaned 2-of-2 counts are upper bounds and are never a rung of the quorum
comparison. After the Coldcard drain, \ShkFourLnPostThirtyLnSharePct\% of dormant 2-of-2 spends in the 30-day window
were channel closes.

\emph{Owners, not attackers.} Five facts say that the waves we count are owners moving their own coins. First, the
list covers nearly all of the theft: Coldcard Watch's \CwBtc{}~BTC lies between our ledger sums for the listed
addresses in a primary and an extended window around the drain (\BdlPrimaryBtc{} and \BdlExtendedBtc{}~BTC), and the
\GalaxyGapLo{}--\GalaxyGapHi{}~BTC by which Galaxy Research's total, which includes privately reported victims, exceeds
the list is \AuditGalaxyGapLoPctOfExcess--\AuditGalaxyGapHiPctOfExcess\% of the 30-day single-key excess, far too small to
explain the wave. Second, the Week-1 exposed single-key spends went to \ConcShkFourWpkhDistinctDestWkOne{} distinct
destinations, and the ten most frequent carry \EcnConcColdcardWpkhWkOneToptenSharePct\% of the excess, where a few thieves would
use a few scripts. Third, in the
drain's primary window no multisignature output was drained (\AuditDrainedMultisigUtxos{} outputs); single-key
outputs carried \AuditDrainedSingleKeyPctBtc\% of the drained BTC, yet \texttt{P2WSH} vaults moved too. Fourth, the
timing differs: by the end of day~0 the attackers had taken \SweepShareByDayZeroPct\% of what they swept (the list's
window opens two days before the drain, so it includes a few earlier spends), while
holders had moved \AuditHoldersDayZeroShareExcessBtcPct\% of their 30-day excess BTC, and \HolderShareByDayOnePct\%
by the end of day~1. Fifth, the 2013 nonce scan finds \RreuseKeysClosure{} recoverable keys, against a Week-1
excess of \ConcShkOneSweepThirtyExcessTxWkOne{} sweep transactions. The exclusion removes \AuditRreuseWkOneRemovedAllAgesTxs{}
Week-1 spends of all ages but \AuditRreuseWkOneRemovedGeThirtyDTxs{} of outputs dormant 30 days or more: a key becomes
recoverable only once it has signed twice, so the spends removed were of young outputs, which the dormant series
does not count.

\subsection{Reproducibility and privacy}
Four probe scripts written during scoping were turned into frozen daily panels, and the paper's pipeline reproduces
the probes byte for byte. Each later stage reads those panels, checks their SHA-256, and runs twice with identical
outputs. Everything released is aggregate: counts and BTC by day, cohort, quorum or value band. No address,
transaction identifier, key, signature value or victim list appears in any output, and Lightning enters only as an
excluded count.

\section{Method}
\label{sec:methods}

\subsection{Registration}
The windows, treated and control series, classification rules and estimators were written down after four scoping
probes had been run and before any estimate in this paper was computed. That is a registration after seeing the
probes, not a blind one. Every later change is logged with its reason, and the registered result is always
reported beside the changed one. Three such additions matter for reading the results: the two attacker exclusions
of Section~\ref{sec:data}, the correction for multiple tests across the 2023 table, and the placebo, survival and
concentration analyses of Section~\ref{sec:res:robust}. None of them replaces a registered estimate.
Two tests were added on 10~December 2026, after the other results had been seen: Randstorm and a direct test of the
Trust Wallet cohort. Their treated and control series, windows and decision rule were specified before either was
estimated, and both join the 2023 correction for multiple tests.

\subsection{Windows and comparisons}
Day~0 is the UTC day of the event (Table~\ref{tab:events}). The primary window is Week~1, days $0..6$, against a
baseline of the preceding 21 to 29 days; the 2023 baselines are shorter because the events are close together.
Each treated series has a control that the flaw could not have reached and that faces the same fees and prices:
two-output spends of the same era and dormancy for 2013, which separate wallet sweeps from ordinary payments; dormant
\texttt{P2PKH} for 2023; and \texttt{P2PKH} created before the flawed firmware existed for 2026.

\subsection{Estimators}
In plain terms, our headline metric is a relative multiplier: a difference-in-differences (DiD) of 2.0 means daily
spends of the exposed script type rose twice as much after the event as the unexposed control, after adjusting for
block-space fees. Formally, we estimate a Poisson pseudo-maximum-likelihood (PPML) DiD on daily
counts~\cite{santossilva2006log} with separate fee-rate slopes for each series (since fee spikes deter bulky legacy
inputs more than SegWit inputs), where $\exp(\beta)$ on the treated-by-post term is the ratio of the treated series'
post/pre change to the control's. Without the fee term it equals the ratio of means. Uncertainty
comes from a moving-block bootstrap over days~\cite{kunsch1989jackknife} (block 3, 399 draws), and we lead with its
95\% percentile interval. Beside it we report the ratio of means, a Newey--West~\cite{newey1987simple} test on the
daily log ratio with lags 3 and 7, Welch's test, a version with price controls, and the largest of the three
daily-log-ratio $p$-values (lag~3, lag~7 and Welch). Daily log-ratio tests are read only for series with at least 20
events a day.

Every null result carries its minimum detectable excess at 80\% power. Across the \RegHolmFamilySize{} Week-1 tests of the 2023 table
we apply the Holm correction~\cite{holm1979simple} at 5\%, separately for the versions with and without the Milk Sad
transactions; a 2023 row is called significant only if it survives Holm.

\subsection{Pace}
For 2026 we measure how fast the excess arrived. The excess is the net, unclamped sum of daily counts minus the
baseline mean over days $0..29$; $p_{50}$ and $p_{90}$ are the first days on which the running sum reaches 50\% and
90\% of that total. We report them by transactions and by BTC, because a few large vaults can carry the BTC. They
have one-day resolution and no confidence interval, so the quorum comparison claims an order, not a ladder of
equal steps.

\subsection{Placebos, survival and concentration}
\emph{Placebo dates.} For each headline series we re-estimate the Week-1 DiD at every quiet date of the same
calendar year whose windows avoid all events by 14 days (\PlaceboNTwentyThree{} dates in 2023), using panels cut with the same definitions (they equal the
event panels on every overlapping day). The placebo $p$ is the share of quiet dates with an estimate at least as far
from 1; when none is, we report the floor $1/(n+1)$.

\emph{Fixed cohorts.} The DiD counts transactions among outputs that keep ageing into the dormant set. As a check we
follow fixed cohorts of outputs: those unspent and already dormant 28 days before the event, per output, to day 90.
We report Kaplan--Meier exits~\cite{kaplan1958nonparametric}, the excess share of the stock that left by day 30
beyond the baseline hazard, and Cox hazard ratios~\cite{cox1972regression} from a piecewise-exponential model with
a baseline for every day and errors clustered by day; attacker sweeps are a competing risk. A vault's quorum is
visible only once its script has been spent, so a quorum hazard is estimated only for vaults whose script was
already revealed before day~0.

\emph{Concentration.} A single batch operator can make a transaction-count wave. For each DiD we report the share of
the excess carried by the ten receiving scripts with the most post-window transactions, and the DiD without them.

\section{Results}
\label{sec:results}

\begin{table*}[t]
\centering\footnotesize
\caption{Events, day 0 (UTC) and its first block, and the baseline window (days relative to day 0). The primary post window is Week~1, days $0..6$, for every event.}
\label{tab:events}
\begin{tabular}{llrll}
\toprule
Event & Day 0 & First block & Threat type & Baseline \\
\midrule
Android \texttt{SecureRandom} alert (CVE-2013-7372) & 2013-08-11 & 251{,}418 & active exploit & $-28..-1$ \\
Trust Wallet extension (CVE-2023-31290) & 2023-04-22 & 786{,}451 & narrow, patched & $-21..-1$ \\
Ledger Recover announcement & 2023-05-16 & 789{,}926 & trust shock, no exploit & $-21..-1$ \\
Milk Sad theft wave (diagnostic) & 2023-07-12 & 798{,}318 & active exploit, before disclosure & $-21..-1$ \\
Milk Sad (CVE-2023-39910) + BitForge (CVE-2023-33241) & 2023-08-08 & 802{,}160 & narrow / off-chain fix & $-21..-1$ \\
Randstorm, BitcoinJS weak key generation (registered) & 2023-11-14 & 816{,}657 & broad, unexploited & $-21..-1$ \\
Ledger Connect Kit (EVM only) & 2023-12-14 & 821{,}075 & placebo & $-21..-1$ \\
Coldcard weak-RNG drain (advisory same day; hotfix next day) & 2026-07-30 & 960{,}172 & active exploit & $-29..-1$ \\
\bottomrule
\end{tabular}
\end{table*}

\begin{figure*}[t]
\centering
\includegraphics[width=\textwidth]{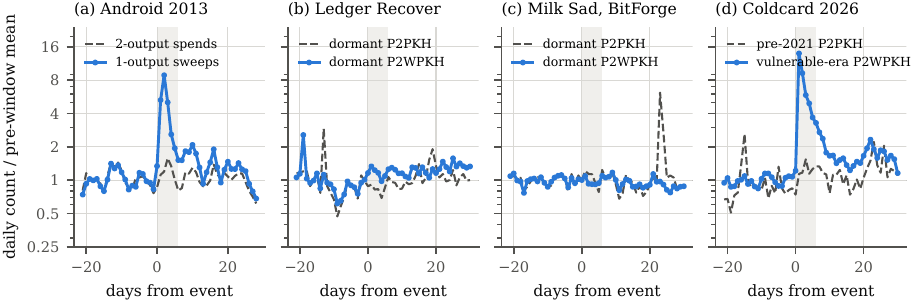}
\caption{Daily dormant spends around four events, each divided by its own baseline mean. Solid: the exposed series;
dashed: its control. Shaded: Week~1. Log scale. The 2023 panels use outputs at least 365 days dormant; Android 2013
uses Android-era \texttt{P2PKH} at least 30 days dormant; Coldcard 2026 uses outputs at least 365 days dormant.}
\label{fig:event}
\end{figure*}

Table~\ref{tab:headline} gives the Week-1 estimates for the headline series and Figure~\ref{fig:event} the daily
paths. The two events with active theft produced large, immediate waves; the 2023 events did not.

\begin{table*}[t]
\centering\footnotesize
\caption{Week~1 transaction-level difference-in-differences, all transactions. DiD: ratio of means; PPML+fee: Poisson DiD with per-series fee slopes and its 95\% moving-block bootstrap CI; HAC: Newey--West (lag 3) $p$ on the daily log ratio; max $p$: the largest of the lag-3, lag-7 and Welch $p$; placebo: share of quiet dates in the same calendar year whose Week-1 DiD is at least as far from 1 ($\leq$ marks the floor $1/(n+1)$ when no placebo date is as extreme).}
\label{tab:headline}
\begin{tabular}{llrrrrrr}
\toprule
Event & Treated vs control & DiD & PPML+fee & 95\% CI & HAC $p$ & max $p$ & Placebo $p$ \\
\midrule
Android 2013 & $n_\mathrm{out}{=}1$ sweeps vs $n_\mathrm{out}{=}2$ & 3.36 & 3.177 & [2.096, 4.486] & $1.3\times10^{-5}$ & 0.0036 & $\leq$0.0037 \\
Ledger Recover 2023 & \texttt{P2WPKH} vs \texttt{P2PKH} & 1.356 & 1.352 & [1.13, 1.854] & $2.5\times10^{-4}$ & $6.3\times10^{-4}$ & 0.071 \\
Ledger Recover 2023 & \texttt{P2WPKH}$\to$\texttt{P2WSH} vs \texttt{P2PKH} & 1.598 & 1.605 & [1.288, 2.279] & $3.5\times10^{-4}$ & $5.3\times10^{-4}$ & 0.045 \\
Milk Sad + BitForge 2023 & \texttt{P2WPKH} vs \texttt{P2PKH} & 0.927 & 0.926 & [0.848, 0.964] & 0.087 & 0.24 & 0.5 \\
Coldcard 2026 & \texttt{P2WPKH} vs \texttt{P2PKH} & 5.065 & 4.349 & [2.969, 7.212] & $1.2\times10^{-6}$ & 0.0018 & $\leq$0.0064 \\
Coldcard 2026 & \texttt{P2WSH} (no Lightning) vs \texttt{P2PKH} & 7.066 & 6.433 & [4.376, 10.959] & $1.1\times10^{-9}$ & $1.0\times10^{-4}$ & $\leq$0.0064 \\
\bottomrule
\end{tabular}
\end{table*}

\subsection{Android 2013: an automated sweep}
\label{sec:res:android}
Android-era wallets swept their keys within days of the alert. Single-output spends of Android-era \texttt{P2PKH}
outputs at least 30 days old rose from \ShkOneSweepThirtyPreTxsDay{} a day in the baseline to
\ShkOneSweepThirtyWkOneTxsDay{} a day in Week~1, peaking on day~\ShkOneSweepThirtyPeakRelDay{} at
\ShkOneSweepThirtyPeakXPre{} times the baseline. Against two-output spends of the same era and age, the Week-1 DiD is
\ShkOneSweepThirtyWkOnePpmlFeeDid{} with fee slopes (95\% CI \ShkOneSweepThirtyWkOnePpmlFeeCiLo{} to
\ShkOneSweepThirtyWkOnePpmlFeeCiHi). The peak came the day after Bitcoin Wallet's version with automatic key rotation
was tagged, which fits an app sweeping its users' keys on update.

The wave faded within a month: the DiD falls to \ShkOneSweepThirtyWkTwelvePpmlFeeDid{} over two weeks and
\ShkOneSweepThirtyPostTwentyEightPpmlFeeDid{} over four. It holds in every variant of Table~\ref{tab:shockone}: for outputs
dormant at least 180 days, for fixed creation cohorts, with the first two days dropped, and without destinations
that received repeated sweeps. Removing the spends of keys recoverable from repeated nonces changes nothing in
Week~1, because none of those transactions falls in the treated or control series there; the excluded version gives the same
\ShkOneSweepThirtyWkOneRreuseExclPpmlFeeDid. The scan cannot see keys exposed in other ways, so the dropped-days row
stays as the guard against thefts on the first two days.

\begin{table}[t]
\centering\footnotesize\setlength{\tabcolsep}{3pt}
\caption{Android 2013: Android-era \texttt{P2PKH} single-output sweeps against two-output spends of the same era and dormancy. The last two rows are the pre-registered drop of the first two days and a proxy for attacker consolidation; the second row removes spends of keys recoverable from repeated ECDSA nonces.}
\label{tab:shockone}
\begin{tabular}{lrrr}
\toprule
Specification & DiD & PPML+fee & 95\% CI \\
\midrule
$\geq$30\,d sweeps, Week~1 (primary) & 3.36 & 3.177 & [2.096, 4.486] \\
\quad without nonce-exposed keys & 3.36 & 3.177 & [2.096, 4.486] \\
$\geq$30\,d sweeps, days $0..13$ & 2.452 & 2.302 & [1.589, 3.422] \\
$\geq$30\,d sweeps, days $0..27$ & 1.85 & 1.816 & [1.266, 2.552] \\
$\geq$180\,d sweeps, Week~1 & 2.132 & 2.066 & [1.602, 2.741] \\
Fixed cohort 100k--241k & 3.795 & 3.589 & [2.325, 5.136] \\
Fixed cohort 115k--241k & 3.801 & 3.596 & [2.329, 5.139] \\
Days $2..6$ (Aug 11--12 dropped) & 3.366 & 3.356 & [1.885, 4.603] \\
No repeated destinations ($K{=}3$) & 3.728 & 3.5 & [2.251, 5.043] \\
\bottomrule
\end{tabular}
\end{table}

\subsection{Coldcard 2026: single-key outputs moved fast}
\label{sec:res:coldcard}
Holders of exposed single-key outputs moved within days of the drain. Spends of vulnerable-era \texttt{P2WPKH}
outputs at least 365 days dormant rose sixfold on their own---from \ShkFourOneOfOnePreTxsDay{} to
\ShkFourOneOfOneWkOneTxsDay{} a day---giving a Week-1 DiD of \ShkFourOneOfOnePpmlFeeDid{} against pre-2021
\texttt{P2PKH} (CI \ShkFourOneOfOnePpmlFeeCiLo{} to \ShkFourOneOfOnePpmlFeeCiHi), so the wave is not an artifact of
the control. Over 30 days the net excess is \ShkFourPTwoWpkhNetThirtyDExcessBtc{}~BTC, half of it by
day~\ShkFourOneOfOneBtcPFifty{} and 90\% by day~\ShkFourOneOfOneBtcPNinety. That excess is broad by value: the
largest transaction carries \ConcShkFourWpkhTopOneTxShareBtcExcessPctPostThirty\% of that BTC and the ten largest
\ConcShkFourWpkhTopTenTxShareBtcExcessPctPostThirty\%. \texttt{P2WSH} vaults moved
\ShkFourWshAllExlnNetThirtyDExcessBtc{}~BTC in excess once public channel closes are removed, but that excess is
concentrated: one transaction carries \ConcShkFourWshAllExlnTopOneTxShareBtcExcessPctPostThirty\% of it
(\ConcShkFourWshAllTopOneTxShareBtcExcessPctPostThirty\% with the closes kept).

After the first month the exposed series ran close to its control: in September the DiD was \ShkFourTailTwoZeroTwoSixZeroNinePTwoWpkhFullVulnDid{}
(CI \ShkFourTailTwoZeroTwoSixZeroNinePTwoWpkhFullVulnCiLo{} to \ShkFourTailTwoZeroTwoSixZeroNinePTwoWpkhFullVulnCiHi).

The attackers were far faster: they had taken \SweepShareByDayZeroPct\% of what they swept by the end of day~0 and
\SweepShareByDayOnePct\% by the end of day~1, the day of the hotfix, while holders had moved \HolderShareByDayOnePct\%
of their excess BTC (Section~\ref{sec:data}).

\subsection{More signers, later moves}
\label{sec:res:quorum}

\begin{table*}[t]
\centering\footnotesize
\caption{Coldcard 2026: dormant spends by script and decoded quorum. Pre: mean transactions per day over days $-29..-1$; Week~1: days $0..6$. DiD: PPML Week-1 ratio against pre-2021 \texttt{P2PKH} with per-series fee slopes. $p_{50}$/$p_{90}$: first day on which the net cumulative excess reaches 50\%/90\% of its 30-day total, by transactions and by BTC (one-day resolution, no CI). Net excess: unclamped, days $0..29$. Concentration: the largest single transaction carries 90.4\% of the 3-of-5 \texttt{P2WSH} 30-day excess BTC (so its BTC days describe one transaction), 39.5\% of the all-\texttt{P2WSH} excess BTC and 2.1\% of the single-key excess BTC. $^\dagger$Not a rung: private-channel closes cannot be removed, so this row is an upper bound.}
\label{tab:ladder}
\begin{tabular}{lrrrrrrrrr}
\toprule
 & \multicolumn{2}{c}{Tx/day} & & & \multicolumn{2}{c}{Tx days} & \multicolumn{2}{c}{BTC days} & \\
\cmidrule(lr){2-3}\cmidrule(lr){6-7}\cmidrule(lr){8-9}
Series & Pre & Wk~1 & DiD & 95\% CI & $p_{50}$ & $p_{90}$ & $p_{50}$ & $p_{90}$ & Net excess BTC \\
\midrule
\texttt{P2WPKH}, vulnerable era (1-of-1) & 2{,}271.45 & 13{,}699 & 4.349 & [2.969, 7.212] & 3 & 22 & 3 & 20 & 114{,}003.5 \\
All \texttt{P2WSH}, Lightning removed & 119.83 & 1{,}008.14 & 6.433 & [4.376, 10.959] & 5 & 22 & 2 & 8 & 49{,}665.9 \\
2-of-3 \texttt{P2WSH} & 92.07 & 731.43 & 5.92 & [4.121, 10.038] & 5 & 22 & 5 & 14 & 23{,}128.6 \\
2-of-3 \texttt{P2SH} & 92.55 & 479.71 & 3.911 & [2.623, 7.016] & 10 & 26 & 3 & 7 & 10{,}023.0 \\
3-of-5 \texttt{P2WSH} & 1.62 & 39.29 & 19.924 & [9.477, 47.937] & 6 & 24 & 2 & 2 & 21{,}719.8 \\
3-of-5 \texttt{P2SH} & 2.34 & 15.43 & 5.216 & [3.513, 10.617] & 5 & 23 & 1 & 26 & 1{,}285.5 \\
$\geq$6-key multisig & 0.93 & 8.71 & 7.871 & [2.731, 29.205] & 16 & 27 & 4 & 23 & 838.7 \\
\addlinespace
2-of-2, Lightning removed$^\dagger$ & 23.83 & 87.43 & 3.071 & [1.986, 4.403] & 7 & 25 & 8 & 25 & 1{,}247.2 \\
\bottomrule
\end{tabular}
\end{table*}

\begin{figure}[t]
\centering
\includegraphics[width=\columnwidth]{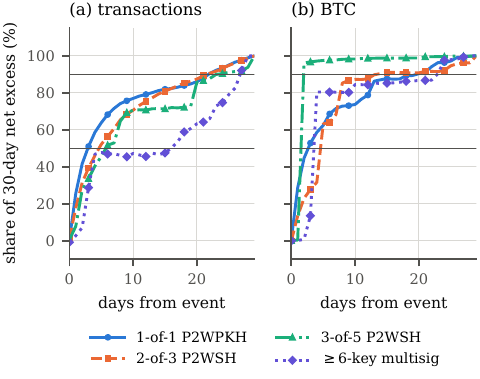}
\caption{Coldcard 2026: running share of each series' 30-day net excess, by transactions (a) and BTC (b).
Horizontal lines: 50\% and 90\%. The ordering in (a) is the registered comparison; (b) is dominated by a few
large vaults.}
\label{fig:quorum}
\end{figure}

Vaults that need more signers reached the middle of their excess later (Table~\ref{tab:ladder},
Figure~\ref{fig:quorum}). Counting transactions, single-key outputs reached half of their 30-day excess by
day~\ShkFourOneOfOneTxPFifty, 2-of-3 \texttt{P2WSH} vaults by day~\ShkFourWshTwoOfThreeTxPFifty, 3-of-5 vaults by
day~\ShkFourWshThreeOfFiveTxPFifty{} and vaults of six or more keys by day~\ShkFourGeSixKeyTxPFifty. The scoping
probe found this order, and the specification then fixed it, so this paper re-derives the order rather than testing
it independently. The one-day step between 2-of-3 and 3-of-5 is within the measure's resolution and is not a
finding. Script type moves timing as much as quorum does: 2-of-3 vaults in \texttt{P2SH} reached half of their excess
on day~\ShkFourShTwoOfThreeTxPFifty, those in \texttt{P2WSH} on day~\ShkFourWshTwoOfThreeTxPFifty. 2-of-3 and 3-of-5 vaults rose clearly in
Week~1 (Table~\ref{tab:ladder}), so their later medians are a delay, not an absence. No multisignature output was drained, and all losses were
single-key (Section~\ref{sec:data}). The later vault moves therefore fit two mechanisms that the ledger cannot
separate: the coordination a signing ceremony needs, and lower urgency, because one weak key cannot spend from a
vault that needs several.

By BTC the order blurs, because a few large vaults carry the value. 3-of-5 vaults moved half of their excess BTC by
day~\ShkFourWshThreeOfFiveBtcPFifty, but that is one transaction, which carries
\ConcShkFourWshThreeOfFiveTopOneTxShareBtcExcessPctPostThirty\% of the rung's 30-day excess BTC. The largest vaults are thin: the six-or-more-key
rung has \ShkFourGeSixKeyWkOneTxs{} Week-1 spends, its daily tests are not evidence, and its Week-1 DiD does not
separate from placebo dates (placebo $p$ \EcnSFourMsGeSixColdcardPermP). Its later median is therefore the weakest
step of the order. 2-of-2 spends rose too once channel closes are removed (DiD \ShkFourTwoOfTwoCleanPpmlFeeDid), but
private channels' cooperative closes stay in that series, so it is reported separately and is not a rung.

\subsection{Who moved, and into what}
\label{sec:res:who}
\begin{figure}[t]
\centering
\includegraphics[width=\columnwidth]{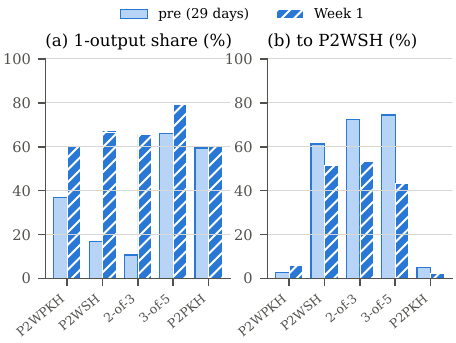}
\caption{Coldcard 2026: share of dormant spends with one output (a) and whose largest output is \texttt{P2WSH} (b),
baseline against Week~1. \texttt{P2WSH} excludes Lightning closes; \texttt{P2PKH} is the control.}
\label{fig:fingerprints}
\end{figure}

Exposed outputs moved the way rotations look: as sweeps. In Week~1 the share of dormant spends with a
single output rose from \ShkFourFpPTwoWpkhVulnPreTwentyNineDNOutOnePct\% to \ShkFourFpPTwoWpkhVulnWkOneSevenDNOutOnePct\%
for exposed \texttt{P2WPKH} and from \ShkFourFpPTwoWshExLnPreTwentyNineDNOutOnePct\% to
\ShkFourFpPTwoWshExLnWkOneSevenDNOutOnePct\% for \texttt{P2WSH}, while the \texttt{P2PKH} control stayed near
\ShkFourFpNegPTwoPkhWkOneSevenDNOutOnePct\% (Figure~\ref{fig:fingerprints}). Counting transactions, the share of exposed \texttt{P2WPKH} spends whose largest output was a \texttt{P2WSH} script
rose from \TransShkFourPTwoWpkhVulnToPTwoWshPctPre\% to \TransShkFourPTwoWpkhVulnToPTwoWshPctWkOne\%
(Table~\ref{tab:destinations}). A \texttt{P2WSH} script stays hidden until it is spent, so these are mostly, not
certainly, multisignature vaults. Moves also ran the other way: the share of 2-of-3 and 3-of-5 vault spends whose
largest output was single-key more than doubled (Table~\ref{tab:destinations}). While the ledger does not show why,
that pattern fits vault holders evacuating funds into a single-key device or exchange deposit while rebuilding a
multisignature setup.

\begin{table}[t]
\centering\footnotesize\setlength{\tabcolsep}{4pt}
\caption{Coldcard 2026: where dormant spends went. Share (\%) of spends whose largest output is the named script type, baseline (days $-29..-1$) and Week~1. The BTC rows weight by output value; one transaction carries \TransShkFourWshTwoOfThreeTopOneTxShareOutputValuePctWkOne\% of the Week-1 2-of-3 output value, so the text relies on the transaction (tx) rows. $^\ast$Without that transaction.}
\label{tab:destinations}
\begin{tabular}{llrr}
\toprule
Flow & Weight & Baseline & Week~1 \\
\midrule
Exposed \texttt{P2WPKH} $\to$ \texttt{P2WSH} & tx & \TransShkFourPTwoWpkhVulnToPTwoWshPctPre & \TransShkFourPTwoWpkhVulnToPTwoWshPctWkOne \\
2-of-3 \texttt{P2WSH} $\to$ \texttt{P2WPKH} & tx & \TransShkFourWshTwoOfThreeToPTwoWpkhPctPre & \TransShkFourWshTwoOfThreeToPTwoWpkhPctWkOne \\
3-of-5 \texttt{P2WSH} $\to$ \texttt{P2WPKH} & tx & \TransShkFourWshThreeOfFiveToPTwoWpkhPctPre & \TransShkFourWshThreeOfFiveToPTwoWpkhPctWkOne \\
\addlinespace
2-of-3 \texttt{P2WSH} $\to$ \texttt{P2WPKH} & BTC & \TransShkFourWshTwoOfThreeVwToPTwoWpkhPctPre & \TransShkFourWshTwoOfThreeVwToPTwoWpkhPctWkOne \\
 & BTC$^\ast$ & \TransShkFourWshTwoOfThreeVwToPTwoWpkhExTopOnePctPre & \TransShkFourWshTwoOfThreeVwToPTwoWpkhExTopOnePctWkOne \\
\bottomrule
\end{tabular}
\end{table}

\begin{figure}[t]
\centering
\includegraphics[width=\columnwidth]{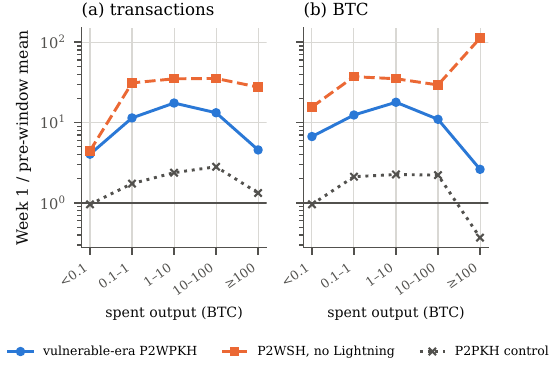}
\caption{Coldcard 2026: Week-1 mean over baseline mean by value of the spent output, transactions (a) and BTC (b).
Log scale. These are raw multiples, not DiDs.}
\label{fig:valuebands}
\end{figure}

Some movement beyond the vulnerable-era window looks precautionary. \texttt{P2WPKH} outputs created before the flawed
firmware shipped---which the flaw could not have produced, though owners unsure of a seed's creation era or firmware
history could not rule out exposure---moved \PrebugExcessBtc{}~BTC in excess within 30 days, half by day~\PrebugPFifty{}
(\AuditPrebugTopOneTxShareBtcExcessPct\% in the largest transaction, \AuditPrebugTopTenTxShareBtcExcessPct\% in the
ten largest). Their Week-1 multiple against \texttt{P2PKH} is large (\AuditPrebugTxDidWkOne-fold, Welch $p$
\AuditPrebugTxDidWkOneP, jumping from \AuditPrebugTxsDayZero{} on day~0 to \AuditPrebugTxsDayOne{} on day~1) because
pre-2021 outputs have a small daily baseline; in BTC moved, this precautionary spillover is under a tenth of the
\ShkFourPTwoWpkhNetThirtyDExcessBtc{}~BTC vulnerable-era excess. The \texttt{P2PKH} control also rose in some value bands (Figure~\ref{fig:valuebands}); if that
rise was precaution too, the DiDs, which net out the control, understate the total that moved.

Holders of mid-sized outputs moved most, and large vaults moved most by value
(Figure~\ref{fig:valuebands}). Exposed \texttt{P2WPKH} spends of under 0.1~BTC rose
\ShkFourTierPTwoWpkhVulnOneTxSurge-fold in Week~1, less than those between 1 and 100~BTC. For \texttt{P2WSH}, BTC spent from outputs of 100~BTC or more rose \ShkFourTierPTwoWshExLnFiveBtcSurge-fold,
amplified by the single large vault move noted above.

\subsection{The 2023 disclosures}
\label{sec:res:twentythree}
None of the 2023 disclosures, Randstorm included, moved dormant outputs detectably (Table~\ref{tab:twentythree}).
Of the \RegHolmFamilySize{} Week-1 tests, \RegHolmSignificantNew{} survives Holm, in both versions of the panel: Ledger
Recover's \texttt{P2WPKH}$\to$\texttt{P2WSH} upgrades (DiD \ShkThreeLedgerrecoverUpgradeWkOnePpmlFeeDid, Holm $p$
\RegHolmSeventeenLedgerRecoverUpgradeP). It is a
modest signal from a small series: ten receiving scripts carry \EcnConcLedgerrecoverUpgradeWkOneToptenSharePct\% of
its excess, without them the DiD is \EcnConcLedgerrecoverUpgradeWkOneDidExtopten, and its placebo $p$ is
\EcnSTwentyThreeUpgradeLedgerrecoverPermP. Ledger Recover's \texttt{P2WPKH} and \texttt{P2WSH} rises do not survive Holm.

\emph{Randstorm.} The broadest flaw of the period moved nothing we can detect. Dormant \texttt{P2PKH} outputs
created in the affected years were spent \RegRandstormTrPreMean{} times a day before day~0 (block
\RegRandstormFirstHeight); the Week-1 DiD is \RegRandstormPpmlFeeDid{} (CI \RegRandstormPpmlFeeCiLo{} to
\RegRandstormPpmlFeeCiHi; Holm $p$ \RegRandstormPHolmSeventeen; placebo $p$ \RegRandstormPlaceboP). Only an excess
above \RegRandstormMdeExcessTxsDayEightyPct{} transactions a day, \RegRandstormMdePctOfPreMean\% of the baseline,
could have been seen, so a smaller response remains possible.

\emph{Trust Wallet.} The direct test follows \texttt{P2WPKH} outputs created from the weak-key window to the
disclosure, where Bitcoin keys from imported weak seeds would be. Its DiD of \RegTrustWalletDirectPpmlFeeDid{} (CI
\RegTrustWalletDirectPpmlFeeCiLo{} to \RegTrustWalletDirectPpmlFeeCiHi) is above 1 only because the control fell
more; it fails Holm (\RegTrustWalletDirectPHolmSeventeen) and the placebo dates (placebo $p$
\RegTrustWalletDirectPlaceboP). The cohort holds every wallet of the period, so only an excess above
\RegTrustWalletDirectMdeExcessTxsDayEightyPct{} transactions a day (\RegTrustWalletDirectMdePctOfPreMean\% of the
baseline) could have been seen. The $\geq$365-day Trust Wallet rows of Table~\ref{tab:twentythree} measure spillover
into older cold storage, not the affected keys.

\begin{table*}[t]
\centering\footnotesize
\caption{The 2023 disclosures, Week~1, PPML difference-in-differences with per-series fee slopes. Above the line, each series is $\geq$365-day dormant and the control is $\geq$365-day dormant \texttt{P2PKH}. Below it, the two tests registered before estimation: Randstorm (\texttt{P2PKH} created in the affected years against \texttt{P2PKH} created after them, both $\geq$365 days dormant) and Trust Wallet direct (\texttt{P2WPKH} created from the first day of the weak-key window to the day before disclosure against \texttt{P2PKH} of the same creation window, both spent $\geq$30 days after creation). CI: 95\% percentile interval of the moving-block bootstrap. $p$: two-sided normal approximation on the bootstrap standard error of the PPML+fee estimate; Holm uses this $p$ and adjusts across the 17 tests of each panel version (bold: survives Holm at 5\%). ``Milk Sad excl.'' drops every transaction spending an output on the public weak-wallet lists. MDE: minimum detectable excess, transactions per day, 80\% power.}
\label{tab:twentythree}
\begin{tabular}{llrrrrrrr}
\toprule
 & & \multicolumn{4}{c}{All transactions} & \multicolumn{2}{c}{Milk Sad excl.} & \\
\cmidrule(lr){3-6}\cmidrule(lr){7-8}
Event & Series & DiD & 95\% CI & $p$ & Holm $p$ & DiD & Holm $p$ & MDE \\
\midrule
Trust Wallet & \texttt{P2WPKH} & 1.153 & [0.971, 1.258] & 0.067 & 0.8 & 1.153 & 0.79 & 331.5 \\
 & \texttt{P2WSH} & 0.571 & [0.179, 3.297] & 0.41 & 1 & 0.571 & 1 & 293.1 \\
 & \texttt{P2WPKH}$\to$\texttt{P2WSH} & 1.263 & [0.885, 1.64] & 0.14 & 1 & 1.263 & 1 & 6.4 \\
\addlinespace
Ledger Recover & \texttt{P2WPKH} & 1.352 & [1.13, 1.854] & 0.016 & 0.25 & 1.358 & 0.22 & 620.1 \\
 & \texttt{P2WSH} & 1.665 & [1.115, 2.719] & 0.021 & 0.31 & 1.673 & 0.28 & 33.7 \\
 & \texttt{P2WPKH}$\to$\texttt{P2WSH} & 1.605 & [1.288, 2.279] & $8.3\times10^{-4}$ & \textbf{0.014} & 1.612 & \textbf{0.012} & 6.2 \\
\addlinespace
Milk Sad theft wave & \texttt{P2WPKH} & 1.003 & [0.933, 1.13] & 0.94 & 1 & 1.003 & 1 & 263.4 \\
 & \texttt{P2WSH} & 0.975 & [0.623, 1.534] & 0.91 & 1 & 0.976 & 1 & 94.8 \\
 & \texttt{P2WPKH}$\to$\texttt{P2WSH} & 0.791 & [0.463, 1.04] & 0.26 & 1 & 0.791 & 1 & 13.3 \\
\addlinespace
Milk Sad + BitForge & \texttt{P2WPKH} & 0.926 & [0.848, 0.964] & 0.031 & 0.4 & 0.926 & 0.4 & 194.5 \\
 & \texttt{P2WSH} & 0.957 & [0.712, 1.437] & 0.81 & 1 & 0.957 & 1 & 96.5 \\
 & \texttt{P2WPKH}$\to$\texttt{P2WSH} & 0.979 & [0.887, 1.342] & 0.84 & 1 & 0.979 & 1 & 10.3 \\
\addlinespace
Ledger Connect Kit & \texttt{P2WPKH} & 0.77 & [0.485, 0.912] & 0.095 & 1 & 0.76 & 1 & 1{,}480.7 \\
 & \texttt{P2WSH} & 1.803 & [0.733, 5.75] & 0.27 & 1 & 1.803 & 1 & 183.7 \\
 & \texttt{P2WPKH}$\to$\texttt{P2WSH} & 1.451 & [0.751, 2.198] & 0.14 & 1 & 1.451 & 1 & 17.9 \\
\midrule
Randstorm & \texttt{P2PKH}, affected years & 0.872 & [0.692, 1.193] & 0.31 & 1 & 0.871 & 1 & 68.9 \\
Trust Wallet, direct & \texttt{P2WPKH}, weak-key window on & 1.074 & [1.024, 1.168] & 0.026 & 0.37 & 1.074 & 0.37 & 1{,}531.8 \\
\bottomrule
\end{tabular}
\end{table*}

The nulls are bounds, not proof that nobody moved. The Milk Sad and BitForge week shows a small decline in
\texttt{P2WPKH} spends (\ShkTwoMilksadbitforgeWpkhWkOnePpmlFeeDid, CI \ShkTwoMilksadbitforgeWpkhWkOnePpmlFeeCiLo{} to
\ShkTwoMilksadbitforgeWpkhWkOnePpmlFeeCiHi) that does not survive Holm and lies inside the placebo range
(placebo $p$ \EcnSTwentyThreeWpkhMilksadbitforgePermP). The Connect Kit placebo shows a raw rise
(\ShkThreeConnectkitWpkhWkOneDid) that the fee slope removes (\ShkThreeConnectkitWpkhWkOnePpmlFeeDid), as expected
for a week in which fees ran \ShkThreeConnectkitFeeRateWkOneOverPre{} times their baseline.

\subsection{Robustness}
\label{sec:res:robust}

\begin{figure}[t]
\centering
\includegraphics[width=\columnwidth]{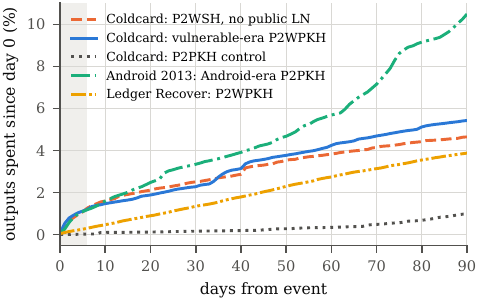}
\caption{Fixed cohorts: share of outputs spent since day~0, per output. Shaded: Week~1.}
\label{fig:cohorts}
\end{figure}

\begin{figure*}[t]
\centering
\includegraphics[width=\textwidth]{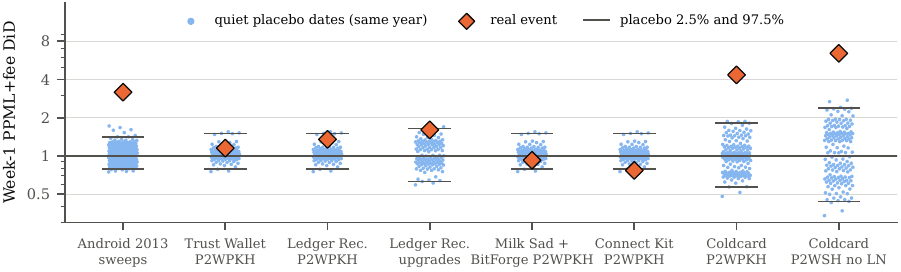}
\caption{Week-1 PPML+fee DiD at quiet placebo dates of the same calendar year (dots) and at the real event
(diamond); bars mark the placebo 2.5\% and 97.5\% quantiles. Log scale.}
\label{fig:placebo}
\end{figure*}

\emph{Placebo dates.} The two theft events stand outside their placebo distributions (Figure~\ref{fig:placebo}).
None of the \PlaceboNShkOne{} quiet dates of 2013 and none of the \PlaceboNShkFour{} of 2026 gives a DiD as extreme
as the real one, so their placebo $p$ is at most \PlaceboFloorShkOne{} and \PlaceboFloorShkFour. The 2023 events
sit inside theirs: the smallest placebo $p$ among them is Ledger Recover's upgrades at
\EcnSTwentyThreeUpgradeLedgerrecoverPermP.

\emph{Fixed cohorts.} Following fixed sets of outputs gives the same picture (Table~\ref{tab:survival},
Figure~\ref{fig:cohorts}). By day 30, an extra \KmShkFourWpkhExcessPctDayThirty\% of the
\KmShkFourWpkhEntryOutputs{} exposed \texttt{P2WPKH} outputs had left, beyond what the baseline hazard predicts, and
\KmShkFourWshExcessPctDayThirty\% of \texttt{P2WSH} outputs. Their own Week-1 hazards were
\KmShkFourWpkhWkOneRatio{} and \KmShkFourWshWkOneRatio{} times their baselines; their hazard ratios against the
\texttt{P2PKH} control are larger, \CoxShkFourWpkhHr{} and \CoxShkFourWshHr, because that control's output-level
hazard fell in Week~1 (to \AuditPTwoPkhControlFixedCohortWkOneHr{} of its baseline) while its transaction count rose \AuditPTwoPkhControlTxWkOneOverPre-fold. For the 2013 Android-era cohort the excess is
\KmShkOneExcessPctDayThirty\%, and every 2023 cohort lies between \KmTwentyThreeMin\% and \KmTwentyThreeMax\%. These
output-level hazards are lumpy, because one transaction can spend thousands of outputs, so they support the
transaction-level DiD rather than replace it. Among vaults whose scripts had already been revealed, hazard ratios
against \texttt{P2PKH} are \CoxRevTwoOfThreeHr{} for 2-of-3, \CoxRevThreeOfFiveHr{} for 3-of-5 and \CoxRevGeSixHr{}
for six or more keys, with intervals too wide to order them.

\begin{table*}[t]
\centering\footnotesize
\caption{Fixed cohorts: outputs unspent and already dormant 28 days before the event, followed per output. Pre hazard: exits per 10,000 outputs per day over days $-28..-1$. Week-1 ratio: the Week-1 daily hazard over the pre hazard. Excess: the share of the entry stock that left by day 30 beyond what the pre hazard predicts (negative when fewer left).}
\label{tab:survival}
\begin{tabular}{llrrrrr}
\toprule
Event & Cohort & Outputs at entry & Pre hazard & Week-1 ratio & Exited by day 30 (\%) & Excess (\%) \\
\midrule
Android 2013 & Android-era \texttt{P2PKH} & 6{,}010{,}425 & 9.467 & 1.796 & 3.2876 & 0.4862 \\
Ledger Recover 2023 & \texttt{P2WPKH} & 7{,}944{,}703 & 3.753 & 1.142 & 1.2955 & 0.1757 \\
 & \texttt{P2WSH} & 470{,}642 & 2.316 & 1.174 & 1.0569 & 0.3644 \\
Milk Sad + BitForge 2023 & \texttt{P2WPKH} & 9{,}822{,}503 & 4.757 & 0.813 & 1.0776 & $-$0.3398 \\
Connect Kit 2023 (placebo) & \texttt{P2WSH} & 745{,}374 & 11.423 & 0.093 & 0.8305 & $-$2.5402 \\
Coldcard 2026 & vulnerable-era \texttt{P2WPKH} & 32{,}488{,}752 & 2.287 & 7.526 & 2.254 & 1.5702 \\
 & \texttt{P2WSH}, no public Lightning & 1{,}602{,}939 & 1.854 & 9.724 & 2.4794 & 1.9248 \\
 & \texttt{P2PKH} (control) & 36{,}097{,}110 & 0.76 & 0.426 & 0.1574 & $-$0.0703 \\
\bottomrule
\end{tabular}
\end{table*}

\emph{Concentration.} The theft-event waves are broad. The ten receiving scripts with the most Week-1 spends carry
\EcnConcColdcardWpkhWkOneToptenSharePct\% of the exposed \texttt{P2WPKH} excess in 2026 and
\EcnConcAndroidSweepThirtyWkOneWkOneToptenSharePct\% of the 2013 sweep excess; without them the DiDs are
\EcnConcColdcardWpkhWkOneDidExtopten{} and \EcnConcAndroidSweepThirtyWkOneWkOneDidExtopten.

\emph{Fees, prices and tests.} Adding price controls to the fee slopes leaves the 2013 and 2026 headline DiDs at
\ShkOneSweepThirtyWkOnePpmlFeePriceDid{} and \ShkFourOneOfOnePpmlFeePriceDid. The largest of their lag-3, lag-7 and Welch
$p$-values stays below 0.01 (Table~\ref{tab:headline}).

\section{Discussion}
\label{sec:discussion}

\subsection{What the results mean}
\emph{Theft moves holders; disclosure without theft did not, as far as we can see.} The two events with coins
visibly leaving victims' wallets produced waves far outside their placebo ranges. Randstorm, a widely held
key-generation flaw with no known theft, and the narrow, patched or trust-only 2023 events did not move dormant
outputs above the detection floor. For Randstorm only a rise of more than \RegRandstormMdePctOfPreMean\% of the
baseline could have been seen, so a smaller or slower response remains possible.

\emph{Moving takes days, and vaults take longer.} Even under active theft, half of the single-key excess
transactions took \ShkFourOneOfOneTxPFifty{} days and 90\% took \ShkFourOneOfOneTxPNinety, while the attackers had
taken most of what they would take on day~0. Vaults with more signers moved later. Two mechanisms fit, and the ledger
cannot separate them: the coordination a signing ceremony needs, since each extra signer is a person who must be
reached, make a key and sign; and lower urgency, since no multisignature output was drained and one weak key cannot
spend from a vault that needs several. Script type shifted the timing as much as quorum did.

\emph{The ledger shows the movers, not the share who rotated.} Our estimates count excess movers. In the fixed
cohorts an extra \KmShkFourWpkhExcessPctDayThirty\% of the exposed single-key outputs left by day~30; that is a share
of the exposed stock of outputs, which mixes affected and unaffected keys, not the share of Coldcard holders who
rotated.

\emph{What follows for practice, as far as the data go.} First, a multisignature vault with one weak key lost
nothing in 2026 and gave its holders time. Second, automated sweeps pushed by wallet software---as in Android 2013---produced the fastest defense; offline
cold-storage signers have no auto-update channel, unlike the node platforms measured in earlier papers of this
series~\cite{kumar2026upgradedynamics}, making guided sweep workflows in companion desktop and mobile apps the closest
viable lever. Third, published advisories alone leave holders guessing which UTXOs came from affected firmware:
wallet-level checks of seed creation eras and derivation provenance could spare needless panic moves like the
\PrebugExcessBtc{}~BTC of unaffected pre-flaw \texttt{P2WPKH} that moved after the drain began. Fourth, under active theft most
losses happen on day~0, so preventing weak keys matters more than the speed of the response.

\subsection{Limitations}
\emph{Attribution.} The ledger shows script types and creation blocks, not devices, so each DiD measures movement
of outputs of the exposed kind, by Coldcard users and others who chose to move. The controls, the timing and the
placebo dates make a coincidental cause unlikely; they do not tell us who moved. Nor do they tell us where coins went: a single-output deposit to an exchange looks identical on-chain to a
self-custody sweep to a fresh cold key, so single-output bursts capture full-balance sweeps out of exposed scripts
rather than proving the destination remained in self-custody.

\emph{Attacker contamination.} Each exclusion covers what the public lists or the nonce scan can see. The 2013 scan
finds keys exposed through repeated nonces only; keys broken by other means, and multisignature or bare-key
signatures, are not covered (\RreuseUnattributedSigs{} of the repeated-nonce signatures carry no single key). For comparison, Bos et al.~\cite{bos2014ecc} reported 158 unique public keys with repeated nonces through block
252{,}450 across all script types, whereas our single-key \texttt{P2PKH} scan through block 278{,}195 identifies
\ShkOneRreuseKeysRecoverable{} recoverable keys. The Milk Sad exclusion also drops
owners' sweeps. Private Lightning channels stay in the cleaned 2-of-2 series.

\emph{Measurement.} Quorums are visible only when spent, so the quorum order rests on spend-conditional milestones
with one-day resolution and no confidence interval; the fixed-cohort hazards for revealed vaults are too wide to
confirm it. The six-or-more-key rung is thin. Output-level hazards are lumpy and serve as support. The fee control is
partly a mediator, since a rotation wave itself raises fees, so fee-controlled estimates understate effects rather
than correct them. The specification was fixed after the scoping probes, which had already found the quorum order; the
attacker exclusions, the correction for multiple tests and the placebo, survival and concentration analyses were
added later, and the Randstorm and direct Trust Wallet tests were specified after the other results had been seen,
though before they were estimated. Section~\ref{sec:methods} lists them, and every registered estimate is reported
beside them.

\emph{Events not measured.} Two events may meet our inclusion rule but are not measured: the Cake Wallet seed flaw,
whose disclosure day is ambiguous, and Ill Bloom, whose Bitcoin wallets are not yet confirmed
(Section~\ref{sec:background}). The 2023 nulls say nothing about them.

\emph{Scope.} We study disclosures that let others compute keys now. Exposure of public keys to future quantum
attack is a different threat and is outside this paper.

\subsection{Ethics}
We report aggregates only: counts and BTC by day, cohort, quorum and value band. No address, transaction identifier,
key or signature value appears in this paper or its data. Victim lists published by others were used only to remove
attacker transactions, inside the database, and are not redistributed. The nonce scan identifies that a key is
recoverable without computing it.

\section{Conclusion}
\label{sec:conclusion}
When a key-generation flaw is disclosed, the fix for the software is not the fix for the coins. On Bitcoin's ledger,
holders moved quickly when theft was under way, in 2013 and in 2026. After Randstorm and the other 2023 disclosures,
which lacked it, no movement rose above what we could detect. Even under theft, half of the exposed single-key value took \ShkFourOneOfOneBtcPFifty{} days to move and
vaults with more signers took longer, while attackers took most of what they swept on the first day. Advisories, wallet designs and
incident-response timelines for key-generation flaws should plan for that gap.

\bibliographystyle{IEEEtran}
\bibliography{references}

\end{document}